\documentclass[aps,prper,reprint,superscriptaddress,nofootinbib,longbibliography]{revtex4-2}
\usepackage{graphicx}
\usepackage{amsmath}
\usepackage{booktabs}
\usepackage{xcolor}
\usepackage[colorlinks=true,linkcolor=blue!60!black,citecolor=blue!60!black,urlcolor=blue!60!black]{hyperref}
\graphicspath{{figures/}}
\usepackage{microtype}
\begin{document}

\title{Design and first deployment of DepthSTEM: a misconception-anchored learning environment for in-person introductory physics}

\author{Kamal Benslama}
\email{kbenslama@drew.edu}
\affiliation{Department of Physics, Drew University, Madison, New Jersey 07940, USA}

\date{\today}

\begin{abstract}
Decades of physics education research have produced reliable instruments for diagnosing student misconceptions and reliable classroom practices for confronting them, but in most courses the two live in separate places: the diagnosis in a concept inventory given twice a semester, the confrontation in whatever the instructor remembers to do in class. This paper describes the design and first semester of deployment of DepthSTEM, a learning environment that makes a named misconception the unit around which pre-class reading checks, in-class Peer Instruction, homework, practice, quizzes, and an AI tutor are organized, while the grade continues to rest mostly on closed-book paper exams taken in class without devices. It is a design paper and reports no learning outcomes: the efficacy study follows an IRB protocol under which research consent is collected after final grades by an independent collaborator, and its results will be reported separately. Every item in the bank is written around a named misconception, and every distractor that encodes a known misconception maps to an entry in a curated catalog; the same entry drives the live class display, the grouping of students for peer discussion, the feedback a student sees after a wrong answer, and the hint the tutor is permitted to give. Two instructor-facing loops close the cycle: a student-regulation loop that scaffolds the individual, and a teaching-regulation loop that reports class-level misconception prevalence so the instructor can adjust the next meeting. The system was built by one instructor and deployed in Fall 2026 in a calculus-based introductory mechanics course and, in a reduced configuration, in an upper-division quantum mechanics course. We present the design principles, the data model, the privacy architecture, and the deployment experience, including what the first semester changed in the design. We argue that the contribution is not a new taxonomy or a new instrument, both of which exist, but a coherent and reproducible way to thread them through an ordinary in-person course, and we release the catalog schema on which the design rests.
\end{abstract}

\maketitle

\section{Introduction}
\label{sec:intro}

Introductory physics has an unusually well-mapped set of student misconceptions. The Force Concept Inventory \cite{hestenes1992} and its successors \cite{thornton1998,maloney2001} were built on the premise that a wrong answer is informative only when the distractor encodes a specific, named alternative conception, and three decades of research have cataloged those conceptions and the observations that contradict them \cite{mcdermott1991,disessa1993,docktor2014}. The field also has classroom practices whose effect on those misconceptions is measured and large: Peer Instruction \cite{mazur1997,crouch2001}, Just-in-Time Teaching \cite{novak1999}, and the broader family of active-learning methods \cite{freeman2014}.

What the field lacks is less a method than plumbing. In a typical course the inventory is administered in week one and week fifteen, the clicker questions are written by the instructor the night before, the homework system grades a number right or wrong, and the tutoring, human or artificial, has no idea which of the two dozen known misconceptions a student is carrying into the conversation. Each tool knows something; nothing connects them. The adoption literature suggests that this fragmentation, rather than ignorance of the research, is a large part of why research-based practices are used partially or abandoned \cite{henderson2007}.

This paper describes DepthSTEM, a learning environment designed to connect them. The design decision from which everything else follows is that the \emph{named misconception} is the unit of organization. Every item in the bank is written around a named misconception, every distractor that encodes one maps to an entry in a curated catalog, and that mapping is what the live classroom display shows, what groups students for peer discussion, what the post-class review and the practice engine key on, and what the AI tutor is allowed to address. Two instructor-facing loops use the same signal: one scaffolds the individual student (contingent hints, targeted practice, a readiness view before each exam) and one reports class-level prevalence so that the instructor can adjust the next class meeting.

We are careful about what we claim. None of the components is new. The misconception catalog is in the tradition of the concept inventories; the in-class cycle is Peer Instruction; the pre-class check is Just-in-Time Teaching; the formative loop is assessment for learning \cite{black1998}; the three-layer stack of cognition, metacognition, and self-regulation that the design encodes is Marzano's \cite{marzano2007} and, before that, Anderson and Krathwohl's \cite{anderson2001}. Intelligent tutoring systems have integrated misconception diagnosis with metacognitive scaffolding and instructor dashboards for over a decade \cite{azevedo2010,verbert2013}, and commercial classroom response systems group students by their answers \cite{schell2013}. What we found absent, and what we built, is a single coherent instantiation of these pieces for an ordinary \emph{in-person}, fixed-seat, Peer-Instruction course, anchored on one taxonomy end to end, that one instructor can run without a development team. The contribution is implementation, context, and reproducibility of the design, including the released catalog schema, and in a later paper, evidence.

The paper is organized as follows. Section~\ref{sec:related} positions the design against prior work. Section~\ref{sec:principles} states the design principles. Section~\ref{sec:system} describes the system, from the catalog and item model through the classroom tool, the after-class engines, the AI tutor, and the instructor views. Section~\ref{sec:data} describes the data model and the privacy architecture, which were designed before the first line of application code. Section~\ref{sec:deployment} reports the first semester of deployment, including what it changed in the design. Section~\ref{sec:study} describes the planned efficacy study and Sec.~\ref{sec:limits} the limitations.

\section{Relation to prior work}
\label{sec:related}

\paragraph*{Conceptual change.} The conceptual-change tradition \cite{posner1982} holds that a student abandons an alternative conception only after it has been elicited, confronted with something it cannot explain, and replaced with a model that can. DepthSTEM's catalog schema encodes exactly those three moves (Sec.~\ref{sec:atlas}). Whether misconceptions are best described as coherent theories or as loosely organized phenomenological primitives \cite{disessa1993} is a debate the design does not need to settle: the catalog entries are written as the student would state them, and the mapping from distractor to entry is a modeling convenience that the efficacy study can test rather than assume.

\paragraph*{Concept inventories and the diagnostic distractor.} The FCI \cite{hestenes1992}, FMCE \cite{thornton1998}, and CSEM \cite{maloney2001} established that a well-designed distractor is a measurement. Item-level analysis methods \cite{ding2009} and the normalized gain \cite{hake1998} give the field a common currency. DepthSTEM does not administer these instruments inside the platform and does not reproduce their items; it borrows the design principle and applies it to every item in its own bank, so that a distractor chosen on a Tuesday homework problem contributes to the same misconception profile as a distractor chosen in class on Wednesday.

\paragraph*{Peer Instruction, Just-in-Time Teaching, and response systems.} The predict, discuss, re-vote cycle \cite{mazur1997,crouch2001} and the evidence that peer discussion itself produces the gain \cite{smith2009} are the backbone of the in-class component. Just-in-Time Teaching \cite{novak1999} supplies the pre-class check whose results the instructor reads before class. Commercial response systems, notably Learning Catalytics \cite{schell2013}, already display live histograms and group students by agreement or disagreement with seat awareness. The difference in DepthSTEM is that the grouping and the display operate on the misconception behind the answer rather than on the answer, because the taxonomy is attached to the distractors; and that the data stay on infrastructure the instructor controls, which the research design in Sec.~\ref{sec:data} requires.

\paragraph*{Formative assessment and the two regulation loops.} Black and Wiliam's synthesis \cite{black1998} is the warrant for the teaching-regulation loop: class-level evidence used to adjust instruction, not merely to report it. The student-facing loop draws on contingent scaffolding \cite{wood1976,vygotsky1978}, self-regulated learning \cite{zimmerman2002}, and the metacognitive constructs of calibration and help-seeking \cite{flavell1979}. The three-layer organization of the design (cognition, metacognition, regulation) is Marzano and Kendall's \cite{marzano2007}; we use it as an organizing frame and claim nothing new about it.

\paragraph*{Intelligent tutoring systems and learning-analytics dashboards.} Systems such as MetaTutor \cite{azevedo2010} combine misconception diagnosis, metacognitive scaffolding, and instructor-facing analytics, and the dashboard literature \cite{verbert2013} describes dual-view designs that support both instructor and student regulation. These are mostly individual, online environments. DepthSTEM's in-class component is where the design departs: the diagnostic signal is used in the room, in real time, to decide who talks to whom. The engagement taxonomy of Chi and Wylie \cite{chi2014} describes the intended progression within a class episode, from individual commitment to interactive argument.

\paragraph*{Large language models in physics courses.} Current models can pass introductory physics problems \cite{kortemeyer2023}, which makes an unconstrained chat assistant a threat to formative work rather than a support for it \cite{polverini2024}. DepthSTEM's tutor (Sec.~\ref{sec:tutor}) is therefore designed as a constrained coach whose grounding is the misconception catalog and whose permitted moves are a hint ladder, not an answer. We treat the model as a phrasing engine for a path that the catalog, not the model, has fixed.

\section{Design principles}
\label{sec:principles}

Six principles were fixed before implementation and are revisited whenever a feature is proposed.

\begin{enumerate}
\item \textbf{The misconception is the unit.} Every diagnostic surface produces, and every remedial surface consumes, a reference to a catalog entry. Scores are a by-product.
\item \textbf{Commit before you see.} A student states a prediction before any resolution is shown, in pre-class checks, in class, in practice, and with the tutor. Without the commitment the system is an answer key.
\item \textbf{Two regulation loops, kept distinct.} The student loop acts on one student's evidence; the teaching loop acts on the class's. They read the same signal and are never merged into a single verdict, so that each can be inspected on its own.
\item \textbf{The instructor has the final say.} The system proposes (a reading, a set of pre-class items, a grouping strategy, a re-teaching suggestion); the instructor disposes. Nothing happens to a class because an algorithm decided it should.
\item \textbf{Nothing is hard-coded.} Every date, weight, threshold, window, room layout, and policy lives in a configuration file that the instructor owns. The same code runs a different course from a different file. This is what allowed the second course to be stood up in a day.
\item \textbf{Minimize what is known about the student.} The identity record is as thin as the course allows, every learning record keys on an opaque identifier, and anything that leaves the system for processing carries no identifier at all (Sec.~\ref{sec:data}).
\end{enumerate}

\begin{figure}[t]
\includegraphics[width=\columnwidth]{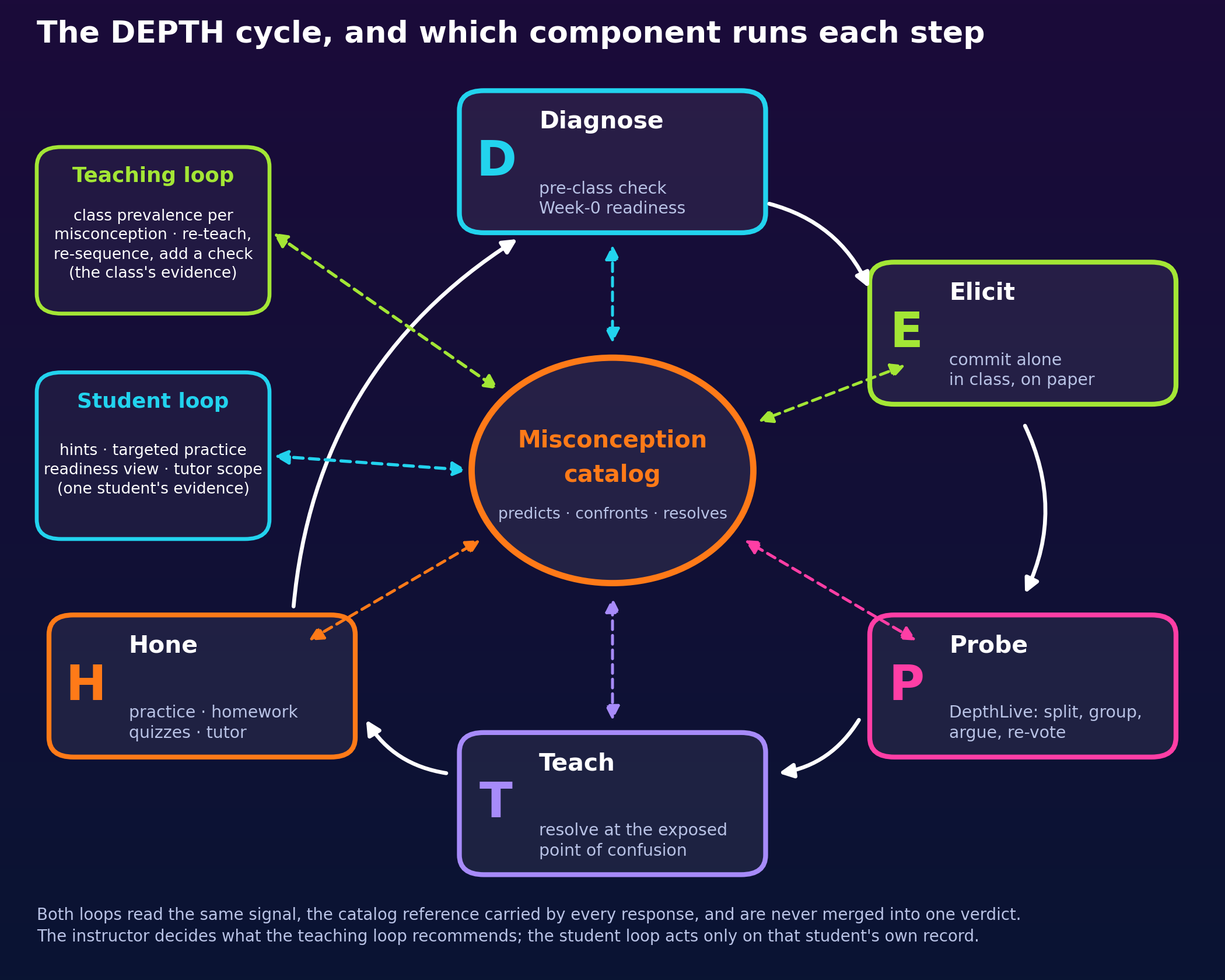}
\caption{\label{fig:loop}The DEPTH cycle and the system components that run each step. The misconception catalog is the hub: every surface writes a reference to it or reads one from it. The two regulation loops (inner, one student; outer, the class) read the same signal and are never merged.}
\end{figure}

The teaching cycle that the principles produce is summarized by the acronym the platform is named for: \emph{Diagnose} the misconception, \emph{Elicit} a prediction, \emph{Probe} it with an observation it cannot explain, \emph{Teach} the corrected model at the exposed point of confusion, and \emph{Hone} it with spaced, misconception-aware practice. Figure~\ref{fig:loop} shows the cycle and which component of the system runs each step.

\section{The system}
\label{sec:system}

DepthSTEM is a web application. The content and configuration are plain text files under version control; a build step compiles them into the static site and the server functions; a managed PostgreSQL database holds the recorded layer. The framework (engines, schemas, and defaults) is separated from the instance (a course's content and configuration), and the separation is enforced by an automated check that no course-specific value appears in framework code. Nothing in the engines or the schemas is specific to physics: the catalog schema, the item types, the episode cycle, the grouping strategies, the homework and quiz engines, and the tutor's hint ladder are written in terms of misconceptions, items, and lectures, and the physics lives entirely in the instance files. The design intent is that another STEM course is a new instance, not a new system. The after-class components (practice, homework, quizzes, the tutor, and the readiness views) are place-independent and run wherever the student is; the in-class component assumes a room, a seat map, and students who can walk to one another, which is why the title says in-person. Everything described in this section is formative scaffolding around a grade determined mostly by three in-class paper exams, two midterms and a final, taken closed-book with no device, which carry seventy percent of the grade in the mechanics course and three quarters in the quantum mechanics course. In the mechanics course a further fifteen percent is the laboratory, graded outside the platform, so the fifteen percent that remains, spread over pre-class checks, homework, in-class participation, quizzes, and a small calibration credit, is the only part of the grade that students earn through the tools, by design: the tools do their work where the stakes are low, and the summative assessment stays where no device can help. The exams are graded by the instructor; where a model proposes a score (Sec.~\ref{sec:grader}), the instructor verifies every paper before anything is released. Most of that fifteen percent is completion or participation credit. The platform prepares students for the exams and tells the instructor where the class stands before them; it has little leverage on the grade, and the exams remain exams, solved by hand on paper in the room. The quantum mechanics deployment (Sec.~\ref{sec:deployment}) exercised that boundary within physics; a deployment in another discipline has not been attempted and is discussed in Sec.~\ref{sec:limits}.

\subsection{The misconception catalog}
\label{sec:atlas}

The catalog is a list of entries with a fixed schema: a stable identifier; the belief stated as the student would hold it; a family (impetus, third law, energy, and so on); the topic it attaches to; what the belief \emph{predicts}, which is the hook used to elicit it; the observation that \emph{confronts} it, which the belief cannot explain; a pointer to the material that \emph{resolves} it; the research basis; and the instructor who approved the entry, since nothing is served unreviewed. The schema is field-agnostic; a chemistry entry fills the same fields with an acid-strength belief and a titration.

At the time of writing the mechanics catalog holds 45 entries across the families of a first-semester course, and a separate quantum-mechanics catalog holds 48. The entries are the instructor's curation of the literature, not a new taxonomy, and their research-basis fields point back to the inventories and papers from which they were drawn. The catalog is not fixed at the start of the term: an instructor can propose a new entry from inside the platform, in the same schema and with the question or pattern that prompted it, and a proposal becomes a served entry only when a reviewer approves it, after which it takes precedence over the shipped baseline; the mechanics catalog grew by a third during the first semester this way, from what the class actually did. The full catalog is served only to the instructor; students and the tutor receive single entries on demand, so that the elicit, confront, resolve text is available at the moment it is needed and never as a bulk download.

\subsection{Items and the distractor map}
\label{sec:items}

\begin{figure}[t]
\includegraphics[width=\columnwidth]{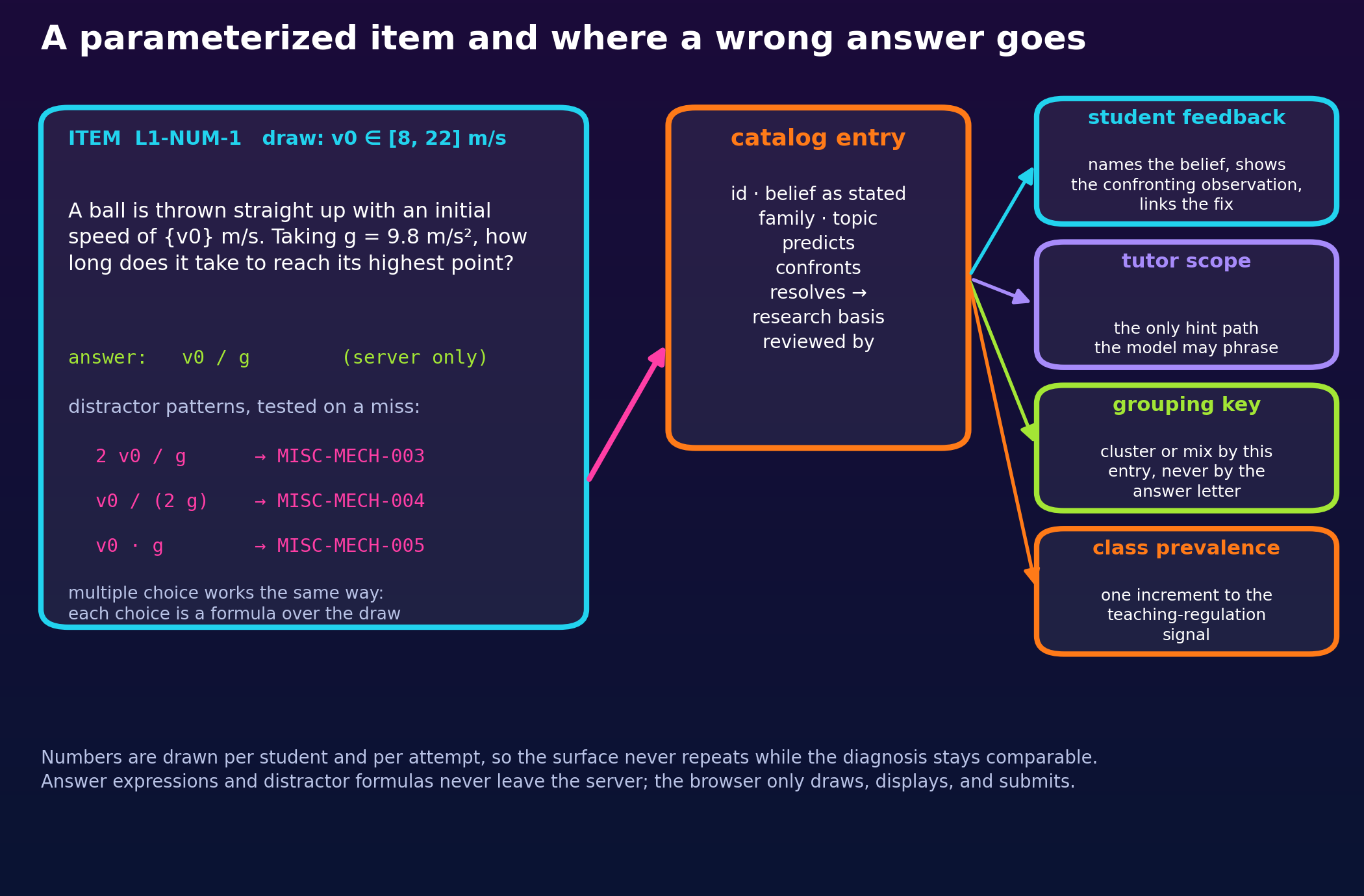}
\caption{\label{fig:item}A parameterized item and its distractor map. The numbers are drawn per student; each wrong choice, or each wrong numeric pattern, points at a catalog entry. The entry then supplies the feedback the student sees, the hint the tutor may give, the grouping key in class, and the increment to the class-level prevalence that the instructor reads.}
\end{figure}

Every item in the bank carries the misconception it is designed to elicit, and every multiple-choice distractor that encodes a known misconception carries the entry; a distractor that is a plain error carries none, so that a tag is a diagnosis rather than a label. Seven item types are supported: multiple choice (static or parameterized, where each choice is a formula evaluated over the same random draw so that the misconception-encoded distractors move with the numbers, with a build-time screen that rejects any item whose distractor can coincide with the right answer over the parameter range and a redraw at run time if one still does); numeric with randomized parameters; graph-read, where the student reads a value from a rendered plot; graph-draw and graph-sketch, where the student constructs a line or a shape; match-graph; and multistep, where a problem is decomposed into checked steps with a diagnosis of approach versus execution. Worked examples throughout follow one problem-solving format, interpret, develop, evaluate, assess, ending with a units check and a line that says what the number means and what the common error would have produced; the multistep item type is that format turned into checked steps. Figure~\ref{fig:item} shows how a parameterized item is rendered and how a wrong answer is routed.

Answer keys never ship to the browser. Each check is graded by a server function that evaluates the item's answer expression and, for a wrong numeric response, tests the distractor formulas attached to the item to decide which named misconception the error most likely reflects. The same grading code serves practice, homework, and quizzes, so a distractor means the same thing everywhere. The bank for the mechanics course held 263 items in late November, roughly half of them multiple choice and most of the rest numeric, with the graph and multistep types making up the remainder.

\subsection{Before class}
\label{sec:preclass}

Each lecture has a reading assignment from the adopted textbook and a short pre-class check, released automatically when the previous lecture is marked finished, so that weekends and holidays are not lost to a gate. The check is a handful of items whose distractors map to the misconceptions the coming class will target. It is graded on completion, not correctness, because its purpose is diagnosis. The instructor opens a pre-class review before the meeting and sees, per misconception, what fraction of the class holds it; this is the first input to the teaching-regulation loop. Each pre-class item also asks for a confidence rating, and the check ends with an optional one-line ``muddiest point''; the review shows the confident-but-wrong count and its share of confident answers, which is the calibration signal and names the students a lecture should reach first, and clusters the muddiest points so the instructor reads themes rather than forty lines.

Before the term, a Week-0 module set covers the mathematics the course assumes (units, estimation, algebra, trigonometry, vectors, graphs as rates, and for the calculus track a derivative-and-integral primer). A short readiness check routes each student to the modules it flags, and completion is defined as having taken the check and opened the flagged modules. Each module carries its own practice drill on the same engine as the lecture practice, with fresh numbers at every attempt and wrong choices linked to the catalog, so a student the check flags can work a weakness down without limit. Week~0 is ungraded, and the AI tutor is deliberately unavailable before the term starts.

\subsection{In class: DepthLive}
\label{sec:depthlive}

\begin{figure}[t]
\includegraphics[width=\columnwidth]{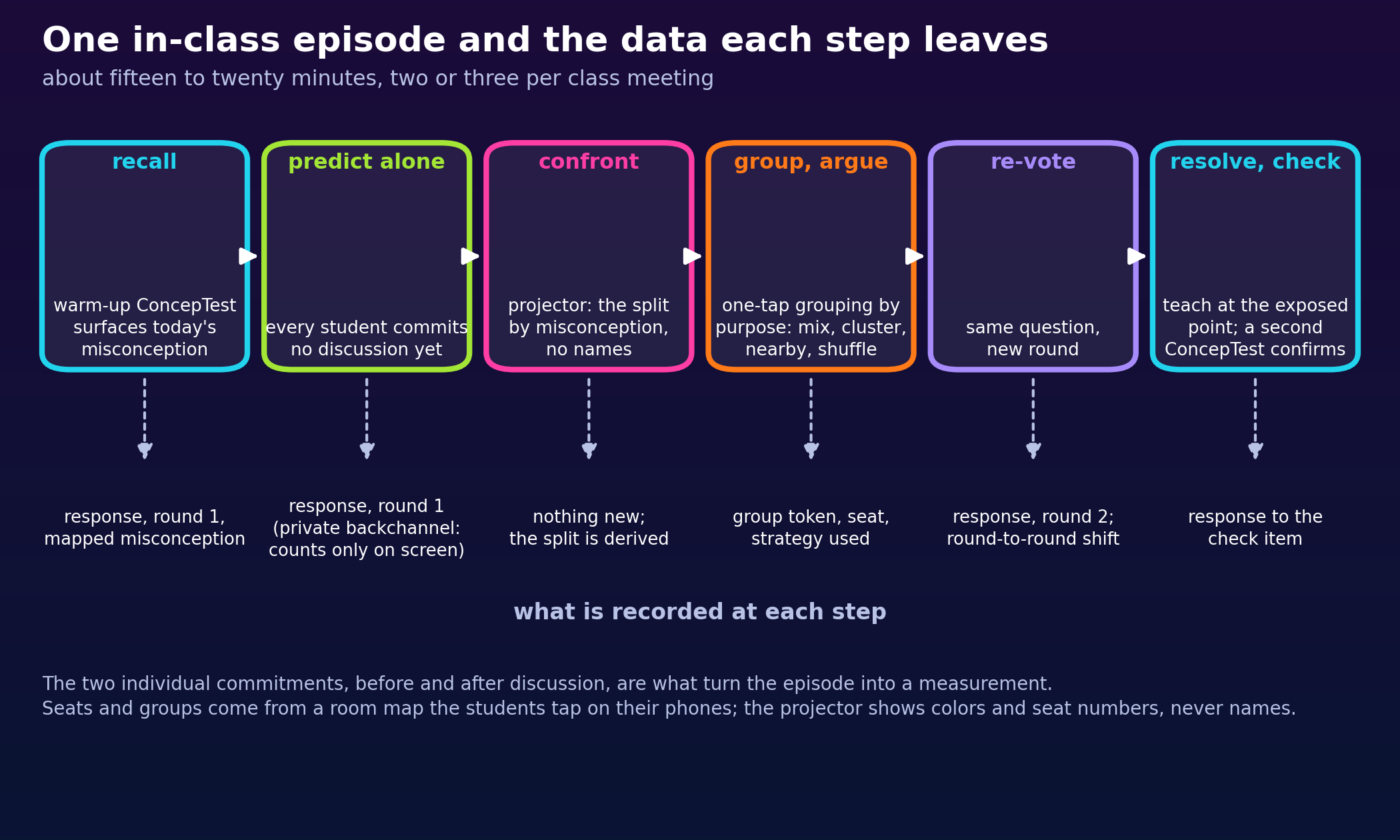}
\caption{\label{fig:episode}One in-class episode, about fifteen to twenty minutes, and the data each step produces. The individual commitment before discussion and the re-commitment after it are what make the round-to-round shift a measurement.}
\end{figure}

The in-class component runs the episode cycle of Fig.~\ref{fig:episode}. The instructor opens a room; students check in on their phones and tap their seat on a map of the actual classroom, whose layout is configuration. The instructor presents the lecture's slide deck from the platform; the presentation stops at the pages where ConcepTests have been placed, so that slides, vote, and reveal run from one screen, and questions not placed on a page wait at the end. The deck is the platform's own or one the instructor has edited and uploaded in its place; the instructor chooses which pages to hide and at which page each ConcepTest is anchored, attaches supplemental files and links to a lecture the same way, and edits the lecture's reading map, goals, worked examples, and ConcepTests in an editor whose result becomes the official version. A ConcepTest is launched; each student commits an answer alone. The projector shows the distribution and, because the distractors are mapped, the misconception behind each cluster; it never shows a name. A private view on the instructor's own device shows the same room map with names and answers. The instructor then forms groups with one tap, choosing a strategy by its pedagogical purpose rather than by a mechanism: mix by disagreement for Peer Instruction, cluster by shared misconception for targeted re-teaching, group nearby seats to minimize walking, or shuffle. Each student's phone shows a colored beacon with a group token, whom to find, and whether to stay (the group's anchor) or walk. After discussion the question is re-polled as a new round, and the shift between rounds is recorded per student. A private backchannel lets a student signal confusion or send a short message; the projector shows only counts. Paper cards remain a fallback for days when devices are unwelcome.

After class, each student can review every question from the meeting: their answer in each round, the correct answer, and for a miss the confronting observation and a fix path (the catalog entry, the lecture's worked example, targeted practice, and the tutor pre-scoped to that misconception). A deterministic per-session debrief lists what was right, what was wrong, and the idea to work on; an optional AI-written version of the same debrief uses only the per-question right-or-wrong and the misconception names.

\subsection{After class: practice, homework, quizzes}
\label{sec:after}

\emph{Practice} is organized around the bank described in Sec.~\ref{sec:items}. Every item is tagged with its lecture, its type, the misconception it elicits, and free tags (for example, word problems written for paper and upload). A practice page exists for each released lecture and a mixed page spans every released lecture. A page deals a round of six items, chosen so that at least one item of each type present in the pool appears, preferring items the student has not seen recently (a list of recent item identifiers is kept on the device, never on the server) and otherwise at random; a wrong answer shows the misconception behind it and a link to the fix, a hint is available, and ``new numbers'' redraws a parameterized item in place. The mixed page samples without replacement with a weight that halves every three lectures back from the most recent, so cumulative practice leans toward current material without abandoning earlier material, and down-weights recently seen items by a further factor. A round answered entirely correctly is recorded as a mastered round and feeds the readiness view; when a student has seen every item in a lecture's pool the page says so plainly, and notes that the numbers and the order keep changing. Items belonging to an open homework are withheld from every practice surface until the homework's due date has passed. The instructor sees only that a student practiced, never what they answered, and the student is told so on the page; the mode boundary is what makes practice data honest.

\emph{Homework} is completion-graded: a genuine attempt earns full credit, with a deterministic late rule that the syllabus states and the code enforces. The student checks each problem (a wrong answer still counts as an attempt), uploads a photograph or PDF of the paper work, and submits. The upload is reviewed asynchronously by the AI model against the problem list and the written feedback is attached to the submission; the instructor's review page shows the exceptions (unmatched or unverified uploads) and a spot-check sample, and the instructor can approve, flag with a note, reopen with no late penalty, or remove credit. While a homework is open, its items are withheld from practice so that students never get instant feedback on the exact problems they will hand in. After submission the problems remain readable on the submitted page with the same numbers the student had, so that the feedback can be reread against the question it answers; this was a student request, made in week seven, and was added in a day.

\emph{Quizzes} are weekly, in class, timed, and graded on performance, and they are the one place where the platform's own grading is the grade of record for problem solving; because they are taken in the room under time, they are the AI-resistant half of the assessment design. Every student receives a different quiz. When the instructor opens the quiz and a student joins by code, the engine assembles that student's set at that moment: five items drawn from the pool of server-graded types (multiple choice and numeric) belonging to the lectures the pace record shows as covered, with about sixty percent from the two most recent lectures and the rest from earlier ones, so that each quiz is cumulative retrieval rather than a test of the week.

The instructor's console projects the code, counts students as they join and submit, runs the timer with a warning in the last minutes, and closes the window with a short grace for submissions already in progress; the codes are never readable from a student's account, so the projected code is the only way in, a student from another section cannot join, and the opened window is what records that the quiz was held.

Items tagged for paper-and-upload work are excluded, and an item that belongs to a homework still open is never drawn. After a simulation of twenty thousand draws showed that about one student in nine would receive a quiz with no calculation at all, the draw was given a minimum of two numeric items, with replacements taken from the earliest lecture in the set so that the recency weighting survives. Numeric parameters are drawn per student, as in practice, so two neighbors with the same item see different numbers.

The draw is submitted with the responses and graded on the server, which re-derives every answer from the recorded parameters; the student sees the score and, after the window closes, the misconception behind each miss. Each student's clock starts when they press Start, so a late arrival still receives the full working time, and a per-student extended-time factor (1.5 or 2.0) is a roster setting, applied without the student having to ask.

Students may bring a printed formula sheet to quizzes and exams; the sheet is generated from a content file of titled parts, the student ticks the parts they need and prints a clean copy whose printed rule, no handwriting, a proctor can check at a glance, and the same sheet is the tutor's reference, so what may be consulted in the room and what the tutor may cite are one document.

The two lowest quiz scores are dropped, which keeps any single quiz low-stakes, and a quiz that was held and not attempted counts as zero unless the absence is excused; a student reports an absence from the site before class, the instructor approves it, and an excused day leaves that student's participation denominator and removes any quiz held that day from what they are expected to take, so an excused student is neither penalized nor advantaged.

Before the term's first quiz the whole chain was rehearsed headless with two hundred simulated draws against the live pace record and the server answer bundle, which caught two defects, one of which would have zeroed the following week's quiz for the whole class; both are described in Sec.~\ref{sec:broke}.

\emph{Practice exams} are posted with a release date and an answer key with a later one, and the exam readiness view combines concept-check history and problem-solving history into a per-topic picture before each exam; a practice final taken as a diagnostic is blended into the readiness row for the final as the freshest evidence.

\subsection{Exams: DepthGrader}
\label{sec:grader}

The proctored exam remains on paper, closed-book, with no device in the room, and remains the instructor's. The platform prints one booklet per student: a cover with the printed name, the exam pages with a machine-readable code on every page, and blank work pages. Names appear on the cover only. After the exam the instructor scans the stack in any order; the codes are read in the browser, the pages are regrouped per student and turned upright, and the cover is never sent further. Against a rubric and an answer key the instructor writes in advance, a language model proposes a score and a one-line reason for each criterion of each problem; the instructor verifies every paper, overriding freely, and nothing is visible to students until the instructor releases it. Students then see their score per criterion with the reason, which is the exam's contribution to the student-regulation loop, and the instructor sees which criteria the class as a whole lost points on, which is its contribution to the teaching-regulation loop. The same rule as everywhere else applies: the model proposes, the instructor decides, and the record keeps both. Once an exam is graded and released, the exam and its worked solutions are available to the section view-only: the pages are rendered on the server and never exist as a downloadable file, a student sees them only when signed in with an active seat and after the release date, each page is watermarked with the viewer's name taken from the verified account rather than from the browser, and every view is recorded in the audit log. Students read them alongside their graded paper.

\subsection{The AI tutor}
\label{sec:tutor}

The tutor is a constrained coach, not an assistant. Its grounding is the course: the lecture list, the misconception catalog, and the current formula sheet. Its scope is the course and the mathematics the course rests on: the Week-0 prerequisites and the calculus the course uses, so a pure mathematics question on any of these is on topic and gets the same hint ladder, and the tutor doubles as a mathematics review coach; anything outside that scope is refused before the model runs. A cheap classifier labels each message on-topic, graded work, or off-topic before the expensive model runs; off-topic requests are refused without a model call. On-topic requests go to the tutor model with a system prompt that enforces a hint ladder: a guiding question first, then a nudge, then a partial step, and a worked example only after a genuine attempt and only on a \emph{different} problem of the same kind. Requests about collected homework or exams lead with a refusal, and a student who is refused three times in a day is paused from the tutor for the rest of that day, so persistence does not buy a fresh attempt at each turn. On exam days the tutor is locked for problem solving by date, computed in the course's time zone before any model call. When a student's reasoning matches a catalog entry the tutor tags it, and the client turns the tag into a link to that entry and to the relevant lecture. Diagrams are produced as small JSON specifications that the client renders with deterministic geometry, after an early version that let the model draw free-hand SVG produced physically wrong free-body diagrams.

Three design facts matter for integrity and privacy. The server stores no transcript; the conversation lives in the student's browser for the session, and the only server record is a daily token count per student used to enforce a fair-use budget. Text sent to the model carries no student identifier. And students are told, on a dedicated page and in the terms, that the tutor can be wrong and is a study aid.

\subsection{Scheduling that follows the instructor}
\label{sec:pace}

On the second day of the pilot the instructor finished Lecture~1 in one meeting and began Lecture~2 a class early. Every page keyed off a calendar fixed at build time, so the site locked the new lecture, dated the pre-class check for the following week, and defaulted the classroom tool to the wrong lecture. The fix was systemic: the calendar now has two layers, a plan (meeting grid, holidays, pinned dates such as exams and quizzes) and a pace (a live record of which lecture is current and when each was finished, advanced by one tap in class). Every surface resolves lecture dates from the pace at view time. Exams and registrar deadlines never move; a published homework due date can move later, never earlier; projected dates are labeled as such. Exam coverage is derived from the lectures actually taught.

A consequence worth stating is that the syllabus, the agenda, the calendar, and every page that mentions a date are views of the same live schedule rather than documents that can drift apart. The syllabus page carries the course policies from the configuration file and a schedule table that is recomputed at view time from the pace record; a printed copy is labeled as a snapshot of that day. The agenda and the calendar page render the same resolution, with future lecture days marked as projected, and the calendar feed that students subscribe to from their phones is regenerated from it, so a lecture that slips by a meeting moves in their calendar without anyone sending an announcement. Pre-class release, homework due dates, quiz coverage, exam coverage, the search index, and the DepthSolo flags all read the same resolver, which is checked by a set of scenario tests (course on plan, ahead, behind, finished early, same-day finishes) each time it changes. The instructor's one tap in class is the only input; the rule that nothing pinned ever moves and nothing published ever moves earlier is what makes the live schedule safe to trust.

\subsection{Class without the instructor: DepthSolo}
\label{sec:solo}

A colleague in teacher education asked, after hearing the design described, whether students could do what they do in class on a day the instructor is away. The answer became a scheduled mode rather than a canceled meeting. It is a contingency inside an in-person course, not a remote mode: the meeting keeps its time slot, the students keep their routine, and the next meeting resumes in the room as usual. The instructor marks specific dates; the student home page, agenda, and calendar flag them in advance, and the mode refuses a quiz or exam day, so a pinned assessment is never silently replaced by a solo session. During the class window (the door opens ten minutes early, and the window is a configuration choice between the class period and the whole day) a student checks in, works a short predict-first warm-up drawn from the practice bank, reads a lecture summary, asks the tutor, and practices until the bell, then signs out.

Three constraints were fixed in a design review before it was built. The lecture summary is \emph{templated}, assembled from the lecture's own reading map, learning goals, ConcepTest subtitles, and worked examples, and never generated by a language model, so that a student alone in the room cannot be taught a hallucination. The day is ungraded and counts for nothing in the gradebook; the instructor receives only an activity digest (who checked in, what they worked on, for how long), never answers. And the mode inherits every guardrail of the ordinary day: the tutor's hint ladder and budget, the exam-day lock, and the practice-mode boundary. DepthSolo ran for the first time on September~14, when the instructor was at a conference, and again in October.

\subsection{The student's view}
\label{sec:student}

The student's home page is the student-regulation loop made visible. Its centerpiece is not a grade but the student's own misconceptions: each entry the student's pre-class, in-class, and practice answers have surfaced, with what the belief predicts, the observation that confronts it, and the fix (the catalog entry, the lecture's worked example, targeted practice, and the tutor pre-scoped to it), grouped by topic. Around it sit what to do now (the next pre-class check, the homework due, the next exam), the daily loop from before class to the live room, the grade computed by the same shared function the instructor's gradebook uses, the private exam-readiness bars, messages from the instructor to the section or to that student, and, once released, the graded exams with their per-criterion feedback. A page that lists what changed since the student's last visit keeps the schedule's movements from surprising anyone.

A recap page supports self-paced review at any point in the term. It derives entirely from the released lectures and the pace record, so it needs no maintenance and grows as the course advances. The student chooses a range of lectures, with one-tap scopes for everything covered so far and for each exam's window (the final's scope is cumulative), and receives per-lecture capsules of learning goals, key questions, and misconception chips, a concept coach grounded in that range, and a practice pool drawn from it.

A site search takes a question in plain language, retrieves excerpts from an index built from the course's own content (lectures, ConcepTests, practice, schedule, syllabus, policies, and the help pages), and has the model answer only from those excerpts, with citations, saying so when the answer is not there. How-to questions are answered from the user guide, which is held on the server and gated by role, so a student's search never sees instructor material. The index carries misconception names but never the catalog's curated text, which is served one entry at a time as everywhere else. A curated help page, written rather than generated and public, answers the common questions and links each answer to the policy it comes from.

\subsection{Instructor views}
\label{sec:instructor}

The instructor's home shows the live pace, the next meeting's pre-class picture, the homework exceptions, and the quiz and exam calendar. A ``run this meeting'' page lays out one meeting day step by step from the same schedule file, from the pre-class picture through the ConcepTests to launch to the homework to review, and the roster shows when each student last opened the site, a last-access stamp rather than time-on-site tracking, chosen as the lighter of the two designs considered.

A class-progress view shows per-topic misconception prevalence across pre-class, in-class, and practice evidence, which is the teaching-regulation signal; it is reported, and the instructor decides whether to re-teach, re-sequence, or add a confront checkpoint.

A gradebook computes every component from one shared grading module, so the number a student sees on their home page and the number the instructor sees are the same function of the same rows. The claim is checked, not assumed: when a student views their grade and readiness the page records a fingerprint of what it showed, with the formula version and the counts behind it; the class-progress page reconciles those fingerprints against its own computation, names the cause of any divergence, and emails the instructor a summary of mismatches.

Components the platform runs (pre-class checks, homework, in-class participation, quizzes, and released exams) are computed from the records; a component graded elsewhere, such as the laboratory, is imported from a spreadsheet matched to accounts. The platform runs beside the institution's learning management system rather than inside it: sign-in is through the institution's identity provider, the course page links to the LMS for what stays there, and roster provisioning and grade pass-back through LTI are planned and were deliberately left for after the pilot, since they require the institution to register the tool.

Access begins with a request: a student asks with their institution email, the instructor confirms they are in the class and approves, waitlists them during the add/drop period, or declines, and only an approved student reaches the recorded experience, so nothing is stored about anyone the instructor has not confirmed. Dropping a student is reversible and excludes them from every view; removal is a separate, final action.

Learning Assistants, the course's peer tutors, have their own view and see no individual student record of any kind. They receive the released course content with answer keys that open only once the pace record shows the class has reached a lecture, an anonymized count of which misconceptions the class is currently showing, computed on the server with identities dropped before anything is returned, and the ability to host practice DepthLive sessions for study groups; those sessions are flagged as practice when created, announced as such in the room, and excluded at the source from participation, the gradebook, and the class-progress view. They never see grades, the roster, per-student progress, exam content, or quizzes.

\section{Data model and privacy architecture}
\label{sec:data}

The data design was settled before the schema was written, because it is cheap to build in and expensive to retrofit.

\paragraph*{Three tiers.} The identity tier holds only what the course needs: institutional email, name, section, enrollment status, and timestamps; no date of birth, address, phone, government identifier, financial, health, or demographic data. The identity record is the only place the email lives; every learning record keys on an opaque internal identifier. The learning-event tier holds item attempts (item identifier and the parameter draw, so the problem is reconstructable without storing its text), the chosen answer, the correct flag, the mapped misconception, timestamps, pre-class and in-class responses by round, homework submissions with their upload and feedback, quiz attempts, and practice summaries. The free-text tier (reasoning explanations, error reports) is kept briefly and purged on a configured schedule; tutor conversations are never stored.

\paragraph*{Enforcement in the database.} Access is enforced by row-level security policies in the database itself: a student reads only their own rows, an instructor only their own section, an assistant only the participation fields, and nothing is public. Sign-in is through the institution's identity provider; the platform never sees a password. Grading, quiz scoring, homework review, and the tutor all run in server functions that verify the caller's session before doing anything, and the keys they use never reach the browser. An append-only audit log records consequential actions with actor, target, and time: quiz windows opened and closed, exam releases and booklet operations, every student view of a graded paper or a solution page, and any correction made on a student's behalf. It is the record that answers ``what happened'' without reconstruction.

\paragraph*{What leaves the system.} Three things go to the language-model provider, Anthropic: tutor messages with the problem text for context, homework uploads for feedback, and the scanned pages of exam booklets for the proposed scores, without the cover that carries the name. None carries a student identifier. Under the provider's commercial terms the content is not used to train models. One honest caveat is recorded in the data inventory given to the institution: a student may have written their name on the page they photographed, or inside an exam booklet despite the instruction on its cover.

\paragraph*{Research separation.} The research use of the data is governed by an IRB protocol that frames the platform as ordinary instruction and the research as a later, consent-based analysis of pseudonymized records. Consent is sought after final grades are submitted, by an independent collaborator who curates and de-identifies the dataset; the instructor analyzes only the de-identified export. This is the coercion mitigation for an instructor studying their own students, and it is why this paper contains no cohort outcomes: at the time of writing no consent exists, and none will until the term ends.

\section{Deployment}
\label{sec:deployment}

\subsection{Setting}

DepthSTEM was deployed from August 31, 2026 in one section of a calculus-based University Physics I course at a small liberal-arts university, meeting three times a week in a fixed-seat room of 48 seats, with a required pre-term Week~0, weekly timed quizzes from the third week, the Force Concept Inventory administered on paper in the last week, outside the platform and never reproduced in it (no pre-test was given this term), two midterm exams, and a final. A second course, an upper-division quantum mechanics course meeting twice a week, ran a reduced configuration from the same date: reading checks, practice with a course-specific catalog and tutor grounding, practice exams, a formula sheet, and the pace mechanism, with written homework handled outside the platform for the first half of the term. The second deployment is the test of the framework-versus-instance separation: it was stood up from a new course file and a new catalog, with no change to the engines.

\subsection{What was built, in what order}

The content pipeline produces, from the course file and the content files, the lecture hub (decks, reading maps, learning goals, ConcepTests, worked examples), the pre-class and practice banks, the homework assignments with computed due dates, the schedule, calendar feed, syllabus, formula sheet, search index, and the tutor's grounding bundle. By mid-October fourteen of the planned nineteen mechanics lectures existed in this form, each with its ConcepTests, pre-class check, practice items, and homework, and all nineteen by the end of November. The order of construction followed the term: a lecture was finished a few days before it was taught, which kept the content honest about what the class could actually use.

\subsection{What the first semester changed}
\label{sec:broke}

We report the failures that produced a design rule, because they are the part of the deployment experience that transfers. The pace incident of September~4 is described in Sec.~\ref{sec:pace}. The pre-flight of the first quiz on September~18 found that thirteen test windows opened during August development had marked two term quizzes as already held, which, under the rule that a held quiz with no attempt scores zero, would have zeroed the following week's quiz for every student; a window now counts only if opened on or after the quiz date. The same rehearsal found that two lectures finished on the same day as a third were invisible to the quiz pool, because coverage was keyed to a lecture's first meeting date and the pace resolver gave that date to only one of them; coverage now also honors the pace log's finished dates. On September~14 a student checked every homework problem, left the page to find the file to upload, and returned to a page that had forgotten the checks; per-problem state is now kept across reloads, and the submit button names what is missing. The server-side expression grader did not parse scientific notation, so three quantum-mechanics items rejected every correct answer; a student reported it, the fix took an hour, and the audit trail showed that no recorded quiz had contained the items, which is the kind of question the data design in Sec.~\ref{sec:data} exists to answer.

Two lessons generalize. First, the two defects that reached students were found by them, reported within a day, and fixed within a day, and the two that did not were caught by a rehearsal that is now run before every quiz; the willingness of students to report is itself a design outcome. The mechanism is a public Report-a-mistake page, open to anyone, whose reports the instructor reviews and whose confirmed fixes are published on a public corrections log that credits the finder, with consent; reporter identities stay private. The homework page also files a report by itself when a student cannot submit, so the cause reaches the instructor even when the student says nothing. Second, each change was recorded in the code with the date and the story, so that the next instructor to run the framework inherits the reasons, not only the behavior.

\subsection{Operating cost}

The platform runs on managed hosting and a managed database, both on the instructor's own accounts, and on a metered language-model API with a hard prepaid ceiling and a per-student daily budget. The marginal cost of the tutor and the homework review for one section over a semester is of the order of a textbook, and the fixed cost is the instructor's time, which was substantial in the build and modest in operation.

\section{The planned efficacy study}
\label{sec:study}

The study is approved as exempt and will be reported separately once consent exists. The outcomes are specified here so that the later report can be read against this one.

\paragraph*{Primary outcomes.} The end-of-term concept inventory, administered on paper outside the platform, is the external anchor, so it measures the course rather than the tool. Because no pre-test was given this term, the class's post-test result is read against published pre- and post-test results for comparable calculus-based courses rather than as a normalized gain; a full pre/post design begins with the next cohort. For each ConcepTest asked both before class (pre-class check) and in class after instruction, the change in the fraction of the class with the correct answer, and for each in-class question re-polled after discussion, the round-one to round-two shift. Both are the standard Peer Instruction measures \cite{crouch2001,smith2009}, computed at the class level.

\paragraph*{Secondary outcomes.} Calibration, defined as the agreement between a student's stated confidence and their correctness, captured on every pre-class item; help-seeking, defined from tutor use and hint-ladder depth; and the relation between a student's misconception profile from pre-class and homework evidence and their performance on the corresponding exam problems.

\paragraph*{Analysis.} Class-level comparisons will be reported as percentages with the class size withheld in public figures, per the instructor's policy for a small course. Student-level analyses will run on the de-identified export only and will use the pseudonymous key by construction. The study is observational within one section; no causal claim about the platform versus an alternative is intended, and the comparison of interest is the within-course trajectory of each misconception.

\section{Limitations}
\label{sec:limits}

The system was built and run by one instructor in one institution, which is both the point (it can be) and the limitation (we do not yet know what a second instructor needs). The catalog is a curation of the literature by that instructor, reviewed by no one else at the time of writing; the entries' research-basis fields make the curation auditable, but auditing it is future work. The second deployment is a reduced configuration and does not test the in-class component in a different room. The framework is field-agnostic by construction, but that is a statement about the code, not about the pedagogy: a chemistry or biology catalog would have to be curated from that field's misconception literature, and whether the elicit, confront, resolve structure and the distractor-level mapping serve those fields as well as they serve mechanics is an empirical question no one has yet asked of this system. The distractor-to-misconception mapping is a modeling choice that the efficacy study can test but this paper cannot. No failure of the AI tutor's guardrails has been observed, but a language model's refusal is not a proof, and we would not run the tutor without the budget ceiling, the daily pause, and the exam-day lock, which do not depend on the model behaving. And the most important limitation is the one the title states: this is a design paper, and the question that matters, whether the integration improves learning over its parts, is open.

\section{Conclusion}
\label{sec:conclusion}

The instruments and the practices that physics education research has produced are good enough that the limiting factor in an ordinary course is no longer knowing what to do but having the plumbing to do it every day. DepthSTEM is an attempt at the plumbing: one taxonomy threaded through pre-class, in-class, after-class, and tutoring, two regulation loops that read it, an instructor who stays in charge, and a data design that lets the same system be a classroom tool on Monday and a research instrument after the grades are in. It ran for a semester, what the semester taught was folded back into the design, and the changes were made by the same person who teaches the course. Nothing in it is physics except the content files, so the same plumbing could in principle carry a chemistry or biology course with its own catalog; that is a design intent, and a claim for someone else's deployment to test. Whether it works, in the sense the field means, is the next paper.

\begin{acknowledgments}
The author thanks the students of PHYS 150 at Drew University in the fall of 2026, who used the platform, reported its faults, and asked for the features that made it better; Professor Kristen Turner, dean of the new college at Drew University, for her ideas, including the question that led to DepthSolo, for her support of DepthSTEM, and for agreeing to read the manuscript; Professor Juliette Lantz, Department of Chemistry, Drew University, for agreeing to read the manuscript; Kenneth Cecire for his support of the QuarkNet center at Drew University; Alexander Rudniy, who will run the consent process and de-identify the data; and the Drew University IRB for its guidance on the consent design. The readers' comments, received after this version was posted, will be incorporated in a revised version. The platform was developed independently on the author's own time and infrastructure. No external funding supported this work.
\end{acknowledgments}

\section*{Use of AI tools}
The pedagogy, the course design, and the course content are the author's own work. The platform's software was written with substantial help from Anthropic's AI coding assistant, under the author's direction, with every change reviewed and tested by the author before it reached students; the design decisions recorded in this paper, and the reasons for them, are the author's. The same assistant helped draft and edit this manuscript from the author's notes, design records, and instructions; the author reviewed every sentence, checked every number against the platform's records, and takes full responsibility for the content. The language models that run inside the platform, in the tutor, the homework review, the proposed exam scores, and the site search, are also Anthropic's models, called through Anthropic's commercial API; they are part of the design described in Sec.~\ref{sec:system} and are a separate matter from how the platform was built.

\section*{Data and materials availability}
No student data are reported in this paper. A public description of the platform is available at \url{https://depthstem.netlify.app}. The misconception catalog schema, with example entries and a validator, is available from the author under an open license. The platform source, the curated catalog content, the item banks, and the authoring formats are not released.

\end{document}